\documentclass[reprint, aps, pra, amsmath, amssymb, superscriptaddress]{revtex4-2}
\usepackage[utf8]{inputenc}
\usepackage[T1]{fontenc}
\usepackage{graphicx}
\usepackage{xcolor}
\usepackage{booktabs}
\usepackage{bm}
\usepackage{amsmath}
\usepackage[colorlinks=true, linkcolor=red, filecolor=magenta, citecolor=blue, urlcolor=blue]{hyperref}

\newcommand{\IITB}{Department of Physics, Indian Institute of Technology Bombay, Powai, Mumbai, Maharashtra 400076, India}
\newcommand{\Quicst}{Centre of Excellence in Quantum Information, Computation, Science and Technology,
Indian Institute of Technology Bombay, Powai, Mumbai, Maharashtra 400076, India}

\begin{document}

\title{Entanglement window for optimally timed quantum annealing}
\author{Vishwabhushan Suresh Gholap} \affiliation{\IITB}


\author{Siddhartha Santra}\affiliation{\IITB} \affiliation{\Quicst}

\begin{abstract}
Quantum annealing seeks the solution of an optimization problem by slowly evolving a quantum system from a trivial initial state toward the ground state of a Hamiltonian encoding the problem.
The slow evolution required for adiabatic quantum annealing on hard problems can outlast the coherence times of current devices, constraining its application in practice.
Repeated annealing at diabatic timescales has been suggested as a remedy, although how to determine the optimal timescales in advance remains an open question.
Using efficient Trotterized simulation of quantum annealing, we show that the first peak and the onset of the plateau of the final-state average single-qubit R\'enyi-2 entropy bracket the optimal annealing time for the hard instances studied.
We propose a practical protocol for annealing near the optimal annealing time. For the hardest instance studied, it reduces the time to solution by four orders of magnitude relative to adiabatic evolution, even with a realistic repetition overhead.
Thus, for hard problems, the ability to repeat the anneal quickly, through fast state preparation and measurement, becomes as important as long coherence times.
\end{abstract}

\maketitle


Quantum annealing~\cite{nishimori1998,farhi2000} addresses optimization problems by mapping the cost function onto a diagonal problem Hamiltonian whose ground state represents the optimal solution~\cite{Lucas2014}. It has been studied extensively as a route to solve hard optimization problems~\cite{Albash2018,hauke2020}.
One of the standard approaches to quantum annealing is based on the adiabatic theorem~\cite{jansen2007,Albash2018}.
Adiabatic quantum annealing initializes the system in the readily prepared ground state of a driver Hamiltonian and then slowly interpolates it toward the problem Hamiltonian~\cite{nishimori1998,farhi2000,farhi2001}. For a sufficiently slow evolution, the system follows the instantaneous ground state and ends in the configuration encoding the solution. Adiabatic quantum computation is polynomially equivalent to the circuit model~\cite{Aharonov2007}. Experimental implementations span superconducting processors~\cite{dwave2011,King2019,King_2022}, Rydberg-atom arrays~\cite{Ebadi2022,Henriet2020}, and trapped ions~\cite{Kim2010,Monroe2021}.

The requirement of long evolution times limits the applicability of adiabatic quantum annealing, which can exceed the coherence times of available qubits. The required annealing time grows as an inverse power of the minimum gap between the ground and the first excited state~\cite{jansen2007,Albash2018}. For hard problems this gap is small, and for increasing system sizes it decreases exponentially~\cite{Amin2009,Young2010,Altshuler2010}. Thus, the resulting annealing times make adiabatic evolution increasingly impractical for large, hard instances, which are of greatest practical interest.

As an alternative, repeated fast anneals in the diabatic regime have been proposed~\cite{Crosson2021}. Each anneal succeeds only with finite probability, but repetition recovers the solution faster than one adiabatic run. For hard instances, the success probability peaks at intermediate annealing times far from the adiabatic regime~\cite{crosson2014differentstrategiesoptimizationusing,Rakcheev2023}, and the resulting optimal time to solution~\cite{Ronnow2014} can be orders of magnitude shorter than its adiabatic counterpart. Advantages of diabatic over adiabatic evolution have further been reported for several model problems~\cite{PhysRevX.6.031010,Cote2023}. However, where this optimal annealing time lies for a given instance remains an open question~\cite{Rakcheev2023}.

Locating the optimal time to solution is therefore crucial, and in this Letter we address this problem using the final-state entanglement entropy, quantified by the R\'enyi-2 entropy
\begin{equation}
S_2(\rho_A) = -\log_2 \mathrm{Tr}\,\rho_A^2 , \qquad \rho_A = \mathrm{Tr}_{\bar{A}}\, |\psi\rangle\langle\psi| ,
\label{eq:renyi2}
\end{equation}
of a subsystem $A$ of the final state $|\psi\rangle$. For hundreds of hard instances, our numerical simulations show that the optimal annealing time is bounded by the first peak of the final-state entropy profile and the onset of its subsequent plateau. Because this window is also obtained from the average single-qubit R\'enyi-2 entropy, $\bar{S}_2 = n^{-1}\sum_{j=1}^{n} S_2(\rho_j)$ with $|A| = 1$, it can be accessed experimentally, as R\'enyi-2 entropies have already been measured with ultracold atoms~\cite{Islam_2015} and trapped ions~\cite{Brydges2019}, and single-qubit values require only local Pauli measurements~\cite{HuangKuengPreskill2020,Elben2023}. The optimal annealing time is, in addition, only weakly correlated with the minimum gap (Pearson correlation of the logarithms $0.03 \le r \le 0.14$), and one window per system size proves sufficient for nearly all instances, which limits the cost to a single calibration run.

Entanglement has long given useful insight in understanding quantum many-body systems. Its spectrum statistics have been linked to irreversibility in quantum dynamics~\cite{Chamon2014,Shaffer2014,Yang2017,Rakovszky2019}, and entanglement has been studied in connection with thermalization~\cite{Kaufman2016,Lukin2019}. We find that entanglement also helps to locate the optimal time to solution of quantum annealing.

\textit{Setup.}---For our numerical simulations we consider MAX-2-SAT instances as they are widely studied in numerical studies and there is a large, publicly available set of hard instances~\cite{Santra_2014,crosson2014differentstrategiesoptimizationusing,Mirkarimi2023}. In MAX-2-SAT, $n$ Boolean variables must be assigned so as to satisfy maximum number of clauses out of $m$ clauses $C_c = (\ell_{c,1} \vee \ell_{c,2})$, where every literal $\ell$ is a variable or its negation. Since a clause is unsatisfied only when both literals are false, we encode the number of unsatisfied clauses in the following diagonal problem Hamiltonian
\begin{equation}
    H_f = \sum_{c=1}^{m} \tfrac{1}{4}(1 + s_{c,1} Z_{i_c})(1 + s_{c,2} Z_{j_c}),
\end{equation}
where $s_{c,k} = +1$ for an unnegated and $-1$ for a negated literal. Every basis state $|z\rangle$ satisfies $H_f|z\rangle = E(z)|z\rangle$, and the ground state $|z_0\rangle$, which violates the fewest clauses, encodes the solution.

For the initial Hamiltonian we consider the transverse field, which has been practically used in various platforms~\cite{dwave2011,King_2022,Ebadi2022,Kim2010}. The annealing schedule is taken to be linear~\cite{farhi2001}. The system thus starts in the driver ground state $|+\rangle^{\otimes n}$ and evolves under
\begin{equation}
H(s) = -(1-s)\sum_{j=1}^{n} X_j + s\,H_f , \qquad s = t/T ,
\label{eq:Hanneal}
\end{equation}
where $T$ is the total annealing time expressed in units of $\hbar/E$, where $E$ is the energy scale of the hardware. The minimum gap $g_{\min}$ between the instantaneous ground and first excited states of $H(s)$ has been the defining quantity for hardness~\cite{farhi2001,Amin2009,Young2010,Altshuler2010}, which limits the total annealing time in adiabatic quantum annealing~\cite{jansen2007,Albash2018}.

In quantum annealing, a single anneal succeeds with probability $P(T) = |\langle z_0|\psi(T)\rangle|^2$, where $|\psi(T)\rangle$ is the final state. Since the anneal must be repeated on average $1/P(T)$ times, and each repetition costs the annealing time plus an overhead $t_0$ for state preparation and measurement, the expected time to solution is
\begin{equation}
\mathrm{TTS}(T) = \frac{T + t_0}{P(T)} .
\label{eq:TTS}
\end{equation}
For long anneals, the success probability is set by a single Landau--Zener transition at the minimum gap~\cite{Vitanov1996,shevchenko2010}, $P = 1 - e^{-\gamma T}$ with $\gamma = \pi g_{\min}^2/(2v)$ and $v$ the slope difference of the two levels with respect to $s$, so that the time to solution saturates at $1/\gamma$. We refer to $T_{\rm ad} = 1/\gamma$ as the adiabatic time and obtain $\gamma$ from the five longest anneals of each instance~(see Supplemental Material~\cite{SM}, which includes Refs.~\cite{Oganesyan2007,Atas2013,Chamon2014,Yang2017}). Diabatic annealing at an annealing time $T$ therefore outperforms adiabatic annealing when
\begin{equation}
\mathrm{TTS}(T) = \frac{T + t_0}{P(T)} < \frac{1}{\gamma} \quad\Longleftrightarrow\quad t_0 < \frac{P(T)}{\gamma} - T .
\label{eq:advantage}
\end{equation}

\begin{figure}[!t]
  \centering
  \includegraphics[width=\columnwidth]{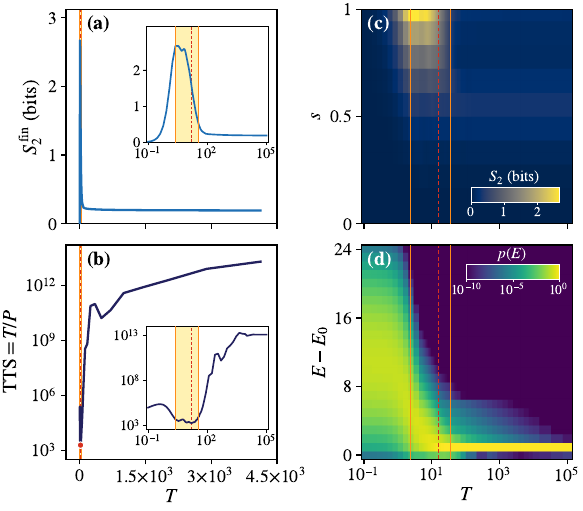}
  \caption{Entanglement window for the 20-qubit instance with the smallest minimum gap, $g_{\min} = 5.4\times10^{-7}$. (a)~Final-state half-system R\'enyi-2 entropy (averaged over 10 bipartitions) and (b)~time to solution versus the annealing time $T$; the insets use a logarithmic $T$ axis, and the dot marks the optimum time to solution~($\mathrm{TTS}(T_{\rm opt})$). (c)~Entropy during the anneal, as a function of $T$ and of the annealing parameter $s$. (d)~Probability of each energy level $E - E_0$ in the final state, versus $T$. In all panels, solid lines mark the window edges $T_{\rm peak}$ and $T_{\rm plateau}$ (shaded in (a) and (b)), and the dashed line marks the optimal annealing time ($T_{\rm opt}$).}
\label{fig:window}
\end{figure}

On current platforms, the overhead per repetition is typically much longer than the anneal itself~\cite{Ebadi2022,Henriet2020,King2019}. For example, in the Rydberg-atom quantum annealing experiment of Ref.~\cite{Ebadi2022}, a typical optimization run of $\sim 10^5$ measurements took $15$~hours of continuous operation, that is, $0.54$~s per repetition. Taking $t_0 = 0.54$~s and $E = \hbar\Omega/2$ with $\Omega/2\pi = 4$~MHz, the 20-qubit instance with the smallest $g_{\min}$ (shown in Figure~\ref{fig:window}) has its optimal annealing time for this $t_0$ at $T = 23.2\,\hbar/E$, which gives $\mathrm{TTS} = (T + t_0)/P(T) = (1.85~\mu\mathrm{s} + 0.54~\mathrm{s}) \times 108 \approx 58$~s, compared with $1/\gamma = 1.2\times10^{13}\,\hbar/E \approx 9.9\times10^{5}$~s. Our simulations are performed in the idealized limit $t_0 = 0$.

We study the 137 publicly available hard instances with $n = 20$ and $m = 60$ clauses~\cite{crosson2014differentstrategiesoptimizationusing,Mirkarimi2023}, together with 150 new hard instances each at $n = 16$, $18$ and $5$ instances at $n = 22$ and $24$, all selected by the same hardness criterion, namely $P_{\rm success}(100)<10^{-4}$~\cite{crosson2014differentstrategiesoptimizationusing}. We characterize the final state $|\psi(T)\rangle$ by its half-system R\'enyi-2 entropy $S_2$ (Eq.~\eqref{eq:renyi2}), averaged over $10$ random bipartitions, whose dependence on $T$ we call the entropy profile, and we also compute the average single-qubit R\'enyi-2 entropy $\bar{S}_2$. All anneals are simulated in the full Hilbert space using Trotter expansion~\cite{Childs2021} with time step $\delta t = 0.1$ and by efficient application of operators using analytic formula of Pauli string matrix element~\cite{gholap2026, SM}.

\textit{Entanglement and quantum annealing.}--Entanglement generated during quantum annealing has long been considered important for computational advantage over classical optimization~\cite{Orus2004,Latorre2004,Mujumdar2010,Santra2025}. 
It has since been witnessed in quantum annealing processors~\cite{Lanting2014}, and entanglement entropies have been measured on platforms capable of annealing, including ultracold atoms~\cite{Islam_2015,Kaufman2016,Lukin2019}, trapped ions~\cite{Linke2018,Brydges2019}, and superconducting circuits~\cite{Neill2016,Koh2023}.
The residual entanglement entropy in the final state, however, has been viewed as undesirable and as an indicator of an unsuccessful anneal~\cite{Hauke2015,Peterson_2018}.
There have been many searches for correlation between entanglement and success probability but no strong correlation has been found~\cite{Hauke2015}. 
In contrast to these previous studies, for instances with very small minimum gaps a sharp relation appears between the entanglement entropy and the optimal time to solution. The optimal time to solution lies between the first peak of the entanglement entropy and the onset of its plateau. This defines a window, henceforth called the entanglement window, of $2.4 \le T \le 41.25\,\hbar/E$ for the instance of Fig.~\ref{fig:window}, which for the parameters of Ref.~\cite{Ebadi2022} corresponds to about $0.19$--$3.3~\mu$s.

\textit{Entanglement window.}---The entanglement window is marked by the first peak of the entanglement entropy at $T_{\rm peak}$ and the onset of its plateau at $T_{\rm plateau}$. This window is observed in instances with a very small minimum gap, whose adiabatic time $1/\gamma$ is far larger than $T_{\rm plateau}$. Beyond $T_{\rm plateau}$, the anneal is slow enough to suppress most excitations, so that the state retains a high probability in the instantaneous ground state up to the minimum gap. At the minimum gap, however, since the adiabatic time is still far away, the probability of a diabatic transition to the first excited state is very high. This traps nearly all of the probability in the degenerate first excited level of $H_f$, henceforth called the trap, as is evident in Fig.~\ref{fig:window}(d). The final state is then spread over the computational states of this degenerate subspace, which leads to an almost constant entanglement entropy, the entanglement plateau. Thus, beyond $T_{\rm plateau}$ the success probability is heavily suppressed by this single diabatic transition. Even the longest anneal, $T = 10^5$, would not beat the optimum time to solution if it always succeeded, since its time to solution would still be $10^5\,\hbar/E$, far above the optimal one. The optimal time to solution therefore cannot lie beyond $T_{\rm plateau}$ for hard instances. For typical instances at 20 qubits, the minimum gap is large, and the adiabatic time is close to $T_{\rm plateau}$. The optimal annealing time shifts towards the adiabatic annealing time~\cite{SM}. Thus, hard instances behave fundamentally differently from typical instances.

Before $T_{\rm peak}$, for the fastest anneals the initial state appears as the final state, and since it has low entanglement, the residual entanglement comes out to be low. As we give more time for long-range correlations to build~\cite{Bravyi2006,Chen_2023}, the entanglement slowly increases and the state gets spread over multiple energy levels, resembling a Boltzmann distribution, as studied in Ref.~\cite{Rakcheev2023}. This leads to an increase in the entanglement entropy up to $T_{\rm peak}$. As the state is spread over multiple excited energy levels, the time to solution before $T_{\rm peak}$ is high, even though the annealing time is short. Anneals before $T_{\rm peak}$ were not found to beat the optimal time to solution.

Between $T_{\rm peak}$ and $T_{\rm plateau}$, the probability of the higher excited states is suppressed, and the entanglement entropy subsequently decreases, because the state is spread only over the lower excited states. During this decrease, the annealing time is not short enough for the state to spread over many higher excited states, and not long enough for a single diabatic transition to trap the probability in the first excited state. In this regime, a sequence of Landau--Zener transitions brings the probability from the higher excited states to the ground state, a process known as the diabatic cascade~\cite{PhysRevX.6.031010,Crosson2021,Fry_Bouriaux_2021}. This slow suppression of the higher excited states is what we observe as the falling edge of the entanglement entropy from $T_{\rm peak}$ to $T_{\rm plateau}$, and it is during this suppression that the optimal time to solution lies.

\textit{Small subsystem entanglement window.}---Measuring the half-system entropy requires access to many-body correlations, which limits its use in experiments. We find, however, that the average single-qubit entropy $\bar{S}_2$ exhibits a similar profile and yields nearly the same window, with $T_{\rm peak}$ and $T_{\rm plateau}$ larger by factors of $1.06 \pm 0.17$ and $1.20 \pm 0.20$, respectively, and the optimum annealing time inside both windows for all the instances studied. R\'enyi-2 entropies have been measured through interference of identical copies~\cite{Islam_2015,Kaufman2016,Lukin2019}, randomized measurements~\cite{Brydges2019,Elben2023}, and classical shadows~\cite{HuangKuengPreskill2020}, on platforms ranging from ultracold atoms to trapped ions and superconducting circuits~\cite{Linke2018,Neill2016,Koh2023}, and their measurement has been proposed for trapped-ion annealers~\cite{Hauke2015}.

\begin{figure}[t]
\centering
\includegraphics[width=\columnwidth]{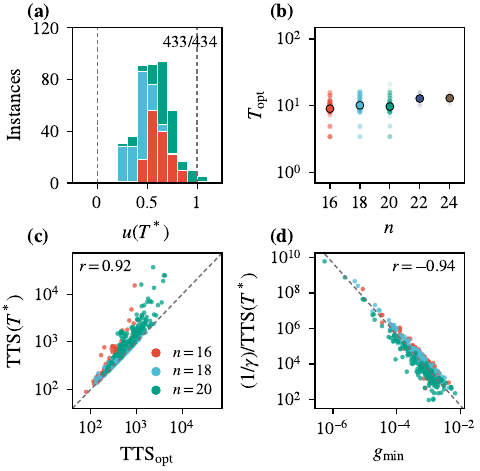}
\caption{Calibration protocol. For each $n$, the $\bar{S}_2$ window is measured on the first instance, and all other instances are annealed at its centre $T^*$ ($T^* = 14.3$, $8.9$, and $17.4$ for $n = 16$, $18$, and $20$). (a)~Position $u$ of $T^*$ [Eq.~\eqref{eq:u}] in the window of every other instance; dashed lines mark the window, which contains $T^*$ for 433 of 434 instances. (b)~Optimal annealing time versus $n$ (geometric mean with standard error; individual instances faint). (c)~Time to solution at $T^*$ versus the optimal time to solution and (d)~Gain $(1/\gamma)/\mathrm{TTS}(T^*)$ versus the minimum gap; the dashed line shows the slope $-2$; $r$ is the Pearson correlation of the logarithms.}
\label{fig:three}
\end{figure}

Since the window is defined by the first peak and the onset of the plateau, it is not necessary to scan the entire entropy profile. Locating such features with a small number of queries is a standard problem with established algorithms, and for a practical implementation any such algorithm can be used. Entanglement has already been tracked over the course of a quantum anneal in a two-qubit NMR experiment~\cite{Peterson_2018}. For our numerical experiments, we use a simple search~\cite{SM}. We start from a total annealing time well before $T_{\rm peak}$, representing the shortest anneal an annealer can handle, and increase it until $\bar{S}_2$ changes by less than $10\%$, which marks the first peak. From this point, we double the total annealing time until three consecutive values vary by less than $10\%$, which marks the plateau. We then refine the first peak by a golden-section search, and the onset of the plateau, where $90\%$ of the fall is completed, by bisection.

\textit{Practical protocol.}---Measuring the window for every instance, however, would be costly. Since the window appears at similar annealing times across instances, we propose the following protocol. For a given system size the window is measured once on a single calibration instance, and every other instance is then annealed  at the geometric centre of this window, $T^* = \sqrt{T_{\rm peak}T_{\rm plateau}}$. To test the proposed protocol, we quantify where an annealing time $T$ lies relative to the window of an instance through
\begin{equation}
u = \frac{\ln\left(T/T_{\rm peak}\right)}{\ln\left(T_{\rm plateau}/T_{\rm peak}\right)} ,
\label{eq:u}
\end{equation}
which equals $0$ at $T_{\rm peak}$, $1$ at $T_{\rm plateau}$, and $1/2$ at $T^*$. Using the first instance of each size for calibration, $T^*$ lies inside the window of 433 of the 434 other instances with $n = 16$--$20$ [Fig.~\ref{fig:three}(a)]. This result does not depend strongly on the choice of the calibration instance, since using every instance in turn for calibration places $T^*$ inside the windows of $(98.4 \pm 8.4)\%$ of the other instances. 

For diabatic quantum annealing at this $T^*$, every repetition also costs $t_0$, so it outperforms adiabatic annealing as long as $(T^* + t_0)/P(T^*) < 1/\gamma$. For $n = 20$, this permits overheads up to $3.9\times10^{3}\,\hbar/E$ for the instance with the largest $g_{\min}$ and up to $1.1\times10^{11}\,\hbar/E$ for the instance with the smallest $g_{\min}$, so harder instances tolerate larger overheads. For the instances studied, annealing at $T^*$ costs little compared with annealing at the true optimum annealing time. As shown in Fig.~\ref{fig:three}(c), the time to solution at $T^*$ remains close to the optimal time to solution. Across all choices of the calibration instance, $T^* - T_{\rm opt} = (2.0 \pm 6.8)\,\hbar/E$.
Thus, one calibration window per system size replaces a separate search for each instance, at the cost of a small increase in the time to solution.

For the instances studied, the time to solution at $T^*$ is only weakly correlated with the minimum gap ($-0.22 \le r \le -0.09$), so the gain $(1/\gamma)/\mathrm{TTS}(T^*)$ grows approximately as $g_{\min}^{-2}$ [Fig.~\ref{fig:three}(d)]. For the hardest 20-qubit instance with $t_0 = 0.54$~s, $\mathrm{TTS}(T^*) \approx 64$~s, which is close to the optimal $58$~s and far below $1/\gamma \approx 9.9\times10^{5}$~s.
As the system size increases, the optimal annealing time changes little [Fig.~\ref{fig:three}(b)]. Due to the simulation cost, we studied five instances each at $n = 22$ and $24$, and how these trends continue at larger sizes remains open.

\textit{Conclusion.}---In this Letter, we studied the relation between the final-state entanglement and the performance of quantum annealing. For all hard instances studied, the optimal time to solution lies between the first peak and the onset of the plateau of the final-state R\'enyi-2 entropy profile. Before the first peak, the state is spread over many excited levels. Beyond the onset of the plateau, most of the probability ends in the first excited level. Only inside this window does the diabatic cascade bring a large part of the probability to the solution.

The same window is obtained from the average single-qubit R\'enyi-2 entropy, which can be measured with local measurements alone. Based on this, we proposed a protocol in which the window is measured once on a single calibration instance, and every other instance of the same size is annealed at its centre $T^*$. For the instances studied, $T^*$ lies inside nearly all windows, and the time to solution at $T^*$ is weakly correlated with the adiabatic time, so the gain over adiabatic annealing grows with the hardness of the instance. This gain tolerates a large overhead per repetition, which makes fast state preparation and measurement as important as long coherence times.

These results are obtained for closed-system dynamics, a linear schedule, MAX-2-SAT problems, and $n \le 24$, and testing them on experimental platforms and at larger system sizes is the natural next step. Thermal excitations and Landau--Zener transitions are present at all annealing times. For short anneals, the excitations dominate and the final distribution is close to a Boltzmann distribution~\cite{Rakcheev2023}, while for long anneals they are suppressed and a single Landau--Zener transition sets the success probability. Inside the window, both processes act together across many levels. Although this dynamics has been studied extensively~\cite{Damski2005,Damski2006,Zurek2005,Dziarmaga2010,sinitsyn2017,shevchenko2010,Soriani2022}, a prediction of where the optimal time to solution lies for a given hard instance was still missing. Our results show that the residual entanglement entropy clearly marks this regime, and it can therefore play an important role in locating the optimum exactly and in understanding the physics that sets it.


\bibliography{references}

\end{document}